\documentclass[%
 reprint,
 amsmath,amssymb,
 aps,
]{revtex4-2}
\usepackage{graphicx}% Include figure files
\usepackage{dcolumn}% Align table columns on decimal point
\usepackage{bm}% bold math
\usepackage{subfig}
\usepackage{caption}
\usepackage[justification=justified,singlelinecheck=false]{caption}
\usepackage{ragged2e}
\usepackage{xcolor}
\usepackage[T1]{fontenc}
\usepackage{multirow}
\input{belle2-symbols.tex} 
\usepackage{float}
\usepackage{makecell}
\usepackage[colorlinks=true,
            linkcolor=blue,
            citecolor=blue,
            urlcolor=blue]{hyperref}
\usepackage{lineno}
\usepackage{orcidlink}

\begin{document}
%\begin{minipage}{0.8\textwidth}
%Publication number: BELLE2-PUB-PH-2025-048\\
%Authors: S. Chutia, V. Bhardwaj\\
%Referees: Luka Santelj (chair), Kai Yi, Junhao Yin\\
%PC Reader: Giuseppe Finocchiaro\\
%Intended journal: Phys. Rev. D\\
%Belle II Preprint:       2026-023 \\
%KEK Preprint:            2026-20 \\    
%Version: 19.0\\
%\vspace{2.1cm}
%\end{minipage}

\preprint{APS/123-QED}

\title{Study of $\chi_{c1}(3872) \to J/\psi \gamma$ and search for $\chi_{c1}(3872) \to \psi(2S) \gamma$ at Belle and Belle II}% Force 
% the current title is more like theoryline breaks with \\

%\author{Authors}
 %%% Paper:    Search for radiative decays $\chi_{c1}(3872) \to \psi(2S) \gamma$ at Belle and Belle II
%%% Journal:  PhysRev
%%% Contacts: V. Bhardwaj, S. Chutia
%%% ====================================================================
%%% Use \input{pub130-orcid} to insert this material into your latex file.
  \author{M.~Abumusabh\,\orcidlink{0009-0004-1031-5425}} % 26883
  \author{I.~Adachi\,\orcidlink{0000-0003-2287-0173}} % 2590
% \author{K.~Adamczyk\,\orcidlink{0000-0001-6208-0876}} % 2239
  \author{A.~Aggarwal\,\orcidlink{0000-0002-5623-3896}} % 24463
% \author{L.~Aggarwal\,\orcidlink{0000-0002-0909-7537}} % 10083
  \author{H.~Ahmed\,\orcidlink{0000-0003-3976-7498}} % 11323
% \author{J.~K.~Ahn\,\orcidlink{0000-0002-5795-2243}} % 7423
  \author{Y.~Ahn\,\orcidlink{0000-0001-6820-0576}} % 14363
  \author{H.~Aihara\,\orcidlink{0000-0002-1907-5964}} % 2223
  \author{M.~Akdag\,\orcidlink{0009-0004-3728-1077}} % 27563
  \author{N.~Akopov\,\orcidlink{0000-0002-4425-2096}} % 9443
  \author{A.~Akram\,\orcidlink{0000-0003-0198-5852}} % 28483
  \author{S.~Alghamdi\,\orcidlink{0000-0001-7609-112X}} % 27804
% ...
% 13403
% \author{S.~Zou\,\orcidlink{0000-0003-3377-7222}} % 19363
\collaboration{The Belle and Belle II Collaborations}

%\collaboration{Belle II Collaboration}%\noaffiliation


%\linenumbers
\begin{abstract}
We report a study of the radiative decay $\chi_{c1}(3872)\to J/\psi\gamma$ and a search for the $\chi_{c1}(3872)\to \psi(2S)\gamma$ transition in $B\to \chi_{c1}(3872)K$ decays, using data samples of $711$ fb$^{-1}$ and $491$ fb$^{-1}$ collected with the Belle and Belle II detectors, respectively, at the center-of-mass energy of the $\Upsilon(4S)$ resonance. We observe the decay  $\chi_{c1}(3872)\to J/\psi\gamma$ in $B^+\to\chi_{c1}(3872)K^+$ decays with a significance of $8.7\sigma$, and find evidence for it in $B^0\to\chi_{c1}(3872)K^0$ decays with a significance of $4.3\sigma$. The corresponding product branching fractions are $\mathcal{B}(B^+\to \chi_{c1}(3872)K^+)\times\mathcal{B}(\chi_{c1}(3872)\to J/\psi\gamma)=(2.52\pm0.34\pm0.13)\times10^{-6}$ and $\mathcal{B}(B^0\to \chi_{c1}(3872)K^0)\times\mathcal{B}(\chi_{c1}(3872)\to J/\psi\gamma)=(2.08\pm0.60\pm0.12)\times10^{-6}$, where the first uncertainty is statistical and the second is systematic. No significant $\chi_{c1}(3872)\to\psi(2S)\gamma$ signal is observed. We measure the ratio of branching fractions $R_K=\mathcal{B}(B^0\to\chi_{c1}(3872)K^0)/\mathcal{B}(B^+\to\chi_{c1}(3872)K^+)=0.83\pm0.26(\mathrm{stat})\pm0.06(\mathrm{syst})$, and set a $90\%$ credible upper limit on the ratio $R_{\psi\gamma}=\mathcal{B}(\chi_{c1}(3872)\to \psi(2S)\gamma)/\mathcal{B}(\chi_{c1}(3872)\to J/\psi\gamma)<1.7$. The measured value of $R_K$ and the upper limit on $R_{\psi\gamma}$ are consistent with an admixture of a compact charmonium and a $D^0 \Dstarzb $  molecular component in the $\chi_{c1}(3872)$. In addition, we find evidence for the decay $B^+\to\chi_{c2} K^+$ with $\chi_{c2}\to J/\psi\gamma$, with a significance of $4.9\sigma$, and measure $\mathcal{B}(B^+\to\chi_{c2} K^+)=(1.56\pm0.29(\mathrm{stat})\pm0.18(\mathrm{syst}))\times10^{-5}$.

\end{abstract}

\maketitle

%\tableofcontents

%\section{\label{sec:level1}First-level heading:\protect\\ The line
%break was forced \lowercase{via} \textbackslash\textbackslash}

\section{INTRODUCTION}
Since its discovery in 2003 by the Belle experiment in the decay of $B^+ \to (J/\psi \pi^+ \pi^-) K^+$ \cite{PhysRevLett.91.262001}, the internal structure of the $X(3872)$, now named $\chi_{c1}(3872)$ \cite{ParticleDataGroup:2026mpi}, has been one of the most intensely debated topics in hadron spectroscopy. Following Belle’s observation, the state was subsequently confirmed and studied by several experiments \cite{PhysRevLett.93.072001, PhysRevLett.93.041801, PhysRevLett.93.162002, LHCb:2011zzp, PhysRevLett.112.092001, CMS:2013fpt, ATLAS:2016kwu}. After more than two decades of experimental and theoretical effort, it has been found that the $\chi_{c1}(3872)$ does not naturally fit into the conventional charmonium spectrum. The close proximity of its mass to the $D^0 \Dstarzb $ threshold makes the loosely bound hadronic molecular interpretation particularly compelling \cite{PhysRevD.69.074005, SWANSON2004189, PhysRevC.69.055202, PhysRevD.76.034007}. At the same time, other explanations, such as charmonium  (e.g. $\chi_{c1}(2P)$)  \cite{PhysRevD.69.054008, PhysRevD.69.094019, PhysRevD.75.114002, PhysRevD.111.074014}, admixture of a molecule with a charmonium component \cite{PhysRevD.79.094013, Dong_2011, PhysRevD.72.114013, CLOSE2004119}, a compact tetraquark \cite{PhysRevD.71.014028, PhysRevD.75.014005, PhysRevD.81.114007, PhysRevD.89.054019} or a charmonium hybrid meson \cite{CLOSE2003210, LI2005306, AlexeyAPetrov_2005} remain active areas of theoretical and experimental investigation. A recent Belle II study of the decay $\chi_{c1}(3872)\to\pi^0\chi_{cJ}$ \cite{Belle-II:2026xdx} disfavors a pure charmonium $\chi_{c1}(2P)$ state, with the measured decay rates being more compatible with predictions based on a molecular interpretation. 

Radiative decays of the $\chi_{c1}(3872)$, particularly the transitions $\chi_{c1}(3872)\to J/\psi\gamma$ and $\chi_{c1}(3872)\to\psi(2S)\gamma$, provide a sensitive probe of its internal structure. Different theoretical models predict distinct values for the ratio of branching fractions, $R_{\psi\gamma}=\mathcal{B}(\chi_{c1}(3872)\to\psi(2S)\gamma)/\mathcal{B}(\chi_{c1}(3872)\to J/\psi\gamma)$. In the $D^0 \Dstarzb $ molecular assumption, the decay $\chi_{c1}(3872)\rightarrow J/\psi\gamma$ proceeds through Vector Meson Dominance (VMD), whereas  $\chi_{c1}(3872)\rightarrow \psi(2S)\gamma$ proceeds mainly through Light Quark Annihilation (LQA) and is therefore strongly suppressed compared to $\chi_{c1}(3872)\rightarrow J/\psi\gamma$. Consequently, the parameter $R_{\psi\gamma}$ is expected to be much less than unity \cite{SWANSON2004189, SWANSON2004197, Dong_2011, PhysRevD.106.074007, Rathaud:2016tys, PhysRevD.109.074009}. In contrast, calculations that model $\chi_{c1}(3872)$ as a $\chi_{c1}(2P)$ state or $c\bar{c}q\bar{q}$ tetraquark predict $R_{\psi\gamma}$ $\geq 1$ \cite{PhysRevD.69.054008, PhysRevD.72.054026, PhysRevD.83.099901, PhysRevD.79.094004, PhysRevD.85.114002, PhysRevD.90.054010, PhysRevD.91.056001, PhysRevD.95.034026, PhysRevD.109.074009}. Finally, scenarios in which the $\chi_{c1}(3872)$ is described as an admixture of a $D^0\Dstarzb$ molecular component and a $c\bar{c}$ component predict a broad range of values for $R_{\psi\gamma}$, typically spanning the range $0.5$--$5$ depending on the relative contributions of the two components \cite{Ortega_2013, Cincioglu:2016fkm, Takeuchi:2017JPSCP, PhysRevD.106.074007}. The first experimental measurement of $R_{\psi\gamma}$ was reported by the BaBar experiment using $424$ fb$^{-1}$ of data \cite{PhysRevLett.102.132001}. They found evidence for both the $\chi_{c1}(3872)\to J/\psi\gamma$ and $\chi_{c1}(3872)\to\psi(2S)\gamma$ decays with significances of $3.6\sigma$ and $3.5\sigma$, respectively, yielding $R_{\psi\gamma}=3.4\pm1.4$. A subsequent study by the Belle experiment, based on $711$ fb$^{-1}$ of data, did not find any significant signal for $\chi_{c1}(3872)\rightarrow \psi(2S)\gamma$ and reported an upper limit of $R_{\psi\gamma}<2.1$ at the $90\%$ confidence level (C.L.) \cite{PhysRevLett.107.091803}. A recent analysis by LHCb in 2024, with $9$ fb$^{-1}$ of data, measured $R_{\psi\gamma}=1.67\pm0.25$ \cite{LHCb:2024tpv}. The BaBar and LHCb measurements are consistent with the upper limit reported by Belle. By contrast, the BESIII measurement of $R_{\psi\gamma}<0.59$ at $90\%$ C.L. with $9$ fb$^{-1}$ \cite{PhysRevLett.124.242001} introduces tension with the existing measurements and calls for more experimental input.

The ratio of branching fractions, $R_K=\mathcal{B}(B^0\to\chi_{c1}(3872)K^0)/\mathcal{B}(B^+\to\chi_{c1}(3872)K^+)$ also provides complementary information on the nature of the $\chi_{c1}(3872)$. In the molecular picture, $R_K$ was initially predicted to be more than an order of magnitude below unity~\cite{PhysRevD.71.074005}, but this holds only in a limited region of parameter space; in general it is governed by the $D\Dstarb $ scattering parameters in the isospin-0 and isospin-1 channels~\cite{PhysRevD.77.014029}. Perturbative QCD (PQCD) calculations that assume $\chi_{c1}(3872)$ to be a $J^{PC}=1^{++}$ charmonium state predict $R_K$ close to unity \cite{Zhang_2023}.  A recent calculation based on a triangle mechanism of $B$ decays to $D\Dstarb $ finds $R_K=0.62\pm 0.13$ \cite{Wu:2023rrp}. The Belle experiment previously measured $R_K=0.50\pm0.14(\mathrm{stat})\pm0.04(\mathrm{syst})$ \cite{PhysRevD.84.052004} in the decay $\chi_{c1}(3872)\to J/\psi\pi^+\pi^-$ which, according to Ref.~\cite{Wang_2023}  suggests that $\chi_{c1}(3872)$ is unlikely to be a pure charmonium state, instead containing a sizable $D^0 \Dstarzb $ molecular component in its wave function. However, using the decay $\chi_{c1}(3872)\to D^0 \Dstarzb $, the Belle experiment obtained $R_K=1.34^{+0.47}_{-0.40}(\mathrm{stat})^{+0.10}_{-0.12}(\mathrm{syst})$ \cite{PhysRevD.107.112011}, while the BaBar experiment measured $R_K=1.0\pm0.6$ using $\chi_{c1}(3872)\to J/\psi\omega$ \cite{PhysRevD.82.011101}. The large experimental uncertainties leave considerable room for improved measurements to further constrain the nature of the $\chi_{c1}(3872)$.

In this work, we present a study of the radiative decays $\chi_{c1}(3872)\to J/\psi\gamma$ and $\chi_{c1}(3872)\to \psi(2S)\gamma$ in $B\to \chi_{c1}(3872)K$ decays, and measure the ratios $R_{\psi\gamma}$ and $R_{K}$. In addition, we study the decays $B\to\chi_{c1}K$ and $B\to\chi_{c2}K$, with $\chi_{c1,2}\to J/\psi\gamma$, which lead to the same final states as $\chi_{c1}(3872)\to J/\psi\gamma$, and measure their branching fractions. Hereafter, we use $\chi_{c1,2}$ to collectively denote $\chi_{c1}$ and $\chi_{c2}$. The abundant and well-measured $B\to\chi_{c1}K$ decay serves as a control channel to validate the analysis procedure and to calibrate the signal shapes. The analysis uses the full Belle data sample and $491$ fb$^{-1}$  of Belle II data. 

\section{DETECTORS AND DATA SAMPLES}

The Belle experiment operated at the KEKB \cite{KUROKAWA20031, 10.1093/ptep/pts102} asymmetric $e^+e^-$ collider, while its successor, Belle II, operates at the SuperKEKB \cite{AKAI2018188} collider in Tsukuba, Japan. Both experiments employ general-purpose, nearly $4\pi$ hermetic detectors with a common detector architecture comprising a vertex detector, central drift chamber, particle-identification systems, electromagnetic calorimeter (ECL), and $K_L$ and muon detector (KLM). The detector components are enclosed within a $1.5$ T superconducting solenoid, with the KLM system located in the iron flux return. Together, these subsystems enable precise vertex and track reconstruction, charged-particle identification, photon reconstruction and detection of electrons, as well as muon identification and detection of long-lived neutral hadrons. The Belle II detector incorporates several upgrades to improve its performance, including a two-layer pixel detector and four-layer silicon vertex detector, an upgraded central drift chamber, and enhanced particle-identification systems based on time-of-propagation and ring-imaging Cherenkov techniques. Detailed descriptions of the Belle and Belle II detectors can be found in Refs. \cite{ABASHIAN2002117, Belle-II:2010dht}.

The Belle data sample corresponds to an integrated luminosity of $711$ fb$^{-1}$, containing  $772\times10^6$ $\Upsilon(4S)$ events, collected between 1999 and 2010. The Belle II data sample, collected between 2019 and 2024, corresponds to $491$ fb$^{-1}$ and contains $520\times10^6$ $\Upsilon(4S)$ events.

Monte Carlo (MC) simulated samples are used to optimize event-selection criteria, determine reconstruction efficiencies, and  signal and background distributions. The generation of  $e^+e^- \to \Upsilon (4S)\to B\bar B$ events is performed using \textsc{EVTGEN} \cite{LANGE2001152} and \textsc{PYTHIA} \cite{Torbjorn_Sjostrand_2006, SJOSTRAND2015159}, with final-state radiation corrected using \textsc{PHOTOS} \cite{BARBERIO1991115}. For the signal MC samples, one of the two $B$ mesons decays inclusively while the other is forced to decay through the signal channel. For the Belle analysis, large MC samples of inclusive $B$ decays containing a $J/\psi$ or $\psi(2S)$ meson are used to identify the dominant background sources and optimize the event-selection criteria. For the Belle~II analysis, inclusive $\Upsilon(4S)\to B\bar B$ MC samples are employed for the same purpose. In the Belle analysis, residual contributions from events without a genuine \(J/\psi\) or \(\psi(2S)\) meson are estimated using data sidebands of the corresponding invariant mass distributions, with a total width three times that of the selected signal window. In Belle~II, backgrounds arising from continuum $e^+e^-\to q\bar q$ $(q=u,d,s,c)$ processes are studied using dedicated MC samples generated with \textsc{KKMC} \cite{JADACH2000260},  with particle decays performed by \textsc{EVTGEN} interfaced to \textsc{PYTHIA}. Detector responses for Belle and Belle~II are simulated using \textsc{GEANT3} \cite{Brun:1987ma} and \textsc{GEANT4} \cite{AGOSTINELLI2003250}, respectively.

Both MC and data are processed using the Belle II analysis software framework (basf2) \cite{Kuhr:2018lps, basf2-zenodo}. The \textsc{B2BII} \cite{Gelb:2018agf} module integrated in basf2 is utilized for conversion of Belle data into basf2-compatible format. 

\section{EVENT SELECTION}
We reconstruct $B\to X K$ decays, where $X$ denotes $\chi_{c1,2}$ or $\chi_{c1}(3872)$ and $K$ represents $K^+$ or $K^0_S$. The $X$ candidates are reconstructed in the $\psi\gamma$ final states, where $\psi$ denotes $J/\psi$ or $\psi(2S)$; the $\psi(2S)\gamma$ mode is considered only for $\chi_{c1}(3872)$. The $J/\psi$ mesons are reconstructed in the $\ell^+\ell^-$ ($\ell=e,\mu$) final states, and the $\psi(2S)$ mesons in the $\ell^+\ell^-$ and $J/\psi\pi^+\pi^-$ final states. The $K^0_S$ candidates are reconstructed in the $\pi^+\pi^-$ final states. 

The selection criteria are optimized separately for Belle and Belle II by maximizing the figure of merit, $N_\text{S}/\sqrt{N_\text{S}+N_\text{B}}$, where $N_\text{S}$ and $N_\text{B}$ denote the expected numbers of signal and background events in the $M_{\psi\gamma}$ windows used for the optimization, defined as $[3.5,3.6]$~GeV/$c^2$ for $\chi_{c1,2}$ and $[3.82,3.92]$~GeV/$c^2$ for $\chi_{c1}(3872)$. Both are estimated from simulated samples normalized to the number of $\Upsilon(4S)$ events  in the data; for the signal, we assume the world-average branching fractions \cite{ParticleDataGroup:2026mpi} for $\chi_{c1,2}$ and the branching fractions from previous measurements \cite{PhysRevLett.107.091803, LHCb:2024tpv} for the $\chi_{c1}(3872)$ modes. For the $B\to\chi_{c1,2}K$ channel, the optimization is performed with the primary objective of maximizing the sensitivity to the $\chi_{c2}$ signal, since the abundant $\chi_{c1}$ signal is largely insensitive to the details of the selection. To avoid experimental bias, the signal region in data is not examined until all the selection criteria are finalized and the signal-extraction procedure is fully established. 
 
All charged tracks used in the signal reconstruction are required to have distances of closest approach to the interaction point of less than 2 cm in the transverse plane and 4 cm along the beam axis, except for the $K^0_S$ decay products. Particle identification (PID) is performed using likelihood ratios constructed for each particle hypothesis from the combined responses of the sub-detectors \cite{NAKANO2002402, Belle-II:2025tpe}. For each track, the PID discriminant for a given particle hypothesis $h$ is defined as $\mathcal{R}(h)=\mathcal{L}_h/\sum_{h'}\mathcal{L}_{h'}$, where $\mathcal{L}_h$ and $\mathcal{L}_{h'}$ denote the likelihoods for the particle hypotheses $h$ and $h'$, respectively, with $h,h'=e,\mu,K,\pi,p,\mathrm{or}\ d$. The $\pi$ and $K$ are identified using binary PID selections, in which only the two relevant particle hypotheses are considered. The corresponding likelihood ratio is defined as $\mathcal{R}(h|h')=\mathcal{L}_h/(\mathcal{L}_h+\mathcal{L}_{h'})$. The PID requirements provide selection efficiencies of $85\%$–$97\%$ ($89\%$–$99\%$) for Belle (Belle II), depending on the particle species. The pion-to-kaon misidentification probabilities are $9\%$ ($7\%$) for Belle (Belle II), while the kaon-to-pion misidentification probability is $8\%$ for both experiments.

Photon candidates are selected from ECL clusters that are not associated with a reconstructed charged-particle track and are required to have more than $85\%$ of their energy deposited in the central $3\times3$ crystals of the $5\times5$ region (excluding the corner crystals for Belle II). The energy of the photon is required to exceed $100$ ($120$) MeV in the Belle (Belle II) samples. In addition, to suppress energy deposits from secondary hadronic interactions and beam-background photons, two boosted decision tree classifiers are employed in Belle II, as described in Ref. \cite{Cheema:2024iek}.

The $K^0_S$ candidates are reconstructed from pairs of oppositely charged tracks assumed to be pions and required to originate from a common vertex. They are subsequently selected using a neural network--based classifier \cite{PhysRevD.97.092003} in Belle and a boosted decision tree \cite{Belle:2021efh} in Belle II. The invariant mass of the $K^0_S$ candidates is required to lie within the range $[0.482,0.514]$ GeV/$c^2$ corresponding to two (three) times the mass resolution for the Belle (Belle II) data sets.

The invariant mass of $J/\psi$ candidates reconstructed from oppositely charged lepton pairs is required to satisfy $2.95(3.03)<M_{ee(\mu\mu)}<3.13$ GeV/$c^2$. For $\psi(2S)\to \ell^+\ell^-$ candidates, the invariant mass is required to lie within $3.63(3.65)<M_{ee(\mu\mu)}<3.72$ GeV/$c^2$. For electrons, bremsstrahlung photons are recovered by adding to the electron energy the energy of photon candidates found within $0.05$ rad of the electron direction at the ECL. The lower mass boundaries differ between the electron and muon modes to account for the radiative tail arising from final-state radiation in the electron channel. These mass windows correspond to approximately three times the respective mass resolutions. For the $\psi(2S)\to J/\psi\pi^+\pi^-$ decay mode, the dipion mass is required to exceed $0.4$ GeV/$c^2$ to suppress combinatorial backgrounds, while a loose requirement of $p_{J/\psi}<2$ GeV/$c$ is applied to the momentum of the $J/\psi$ candidate. In addition, we require $0.58$ GeV/$c^2$ $< \Delta M < 0.60$ GeV/$c^2$, where $\Delta M = M_{J/\psi(\ell\ell)\pi\pi}-M_{J/\psi(\ell\ell)} $. A vertex-constrained fit is applied to all $\psi$ candidates to improve the momentum and invariant mass resolution by requiring the daughter tracks to originate from a common decay vertex. Candidates for which the fit does not converge are discarded.

The $X$ candidates are reconstructed by combining a $\psi$ meson with a photon. An $X$ candidate is combined with a charged or neutral kaon to reconstruct a $B$ meson. Two kinematic variables are used to select the $B$ candidates: beam-constrained mass $M_{\text{bc}}=\sqrt{E^2_{\text{beam}}- p_B^2c^2}/c^2$ and energy difference $\Delta E=E_{\text{beam}}-E_B$, where $E_{\text{beam}}$ is the run-dependent beam energy, and $E_B$ and $p_B$ are the energy and momentum of the reconstructed $B$ meson, both in the center-of-mass frame. We require $M_{\text{bc}}>5.27$ GeV/$c^2$. For $\chi_{c1,2}$, the selected $\Delta E$ window is $[-25,30]$ ($[-30,30]$) MeV for Belle (Belle II), while for $\chi_{c1}(3872)\to J/\psi\gamma$ it is $[-25,35]$ ($[-30,32]$) MeV. For $\chi_{c1}(3872)\to \psi(2S)\gamma$ mode, the requirement is $[-20,20]$ MeV for the $\psi(2S)\to\ell^+\ell^-$ channel and $[-18,20]$ $([-22,20])$ MeV for the $\psi(2S)\to J/\psi\pi^+\pi^-$ channel in Belle (Belle II). A vertex-constrained fit is applied to the reconstructed $B$ mesons, constraining the masses of the $B$ and $\psi$ candidates to their respective world-average \cite{ParticleDataGroup:2026mpi} values to improve the mass resolution of the $X$ candidates, and the candidates with non-convergent fits are excluded from further analysis. The requirement of a $J/\psi$ or $\psi(2S)$ candidate already provides significant suppression of the continuum $e^+e^- \to q\bar{q}$ background. Nevertheless, to further suppress any residual contribution, an additional continuum suppression requirement of $R_2<0.45$ is applied. Here, $R_2$ is the ratio of the second to the zeroth Fox-Wolfram moments \cite{PhysRevLett.41.1581} with values close to zero characteristic of $B\bar B$ events. 

The dominant background to the $X\to J/\psi\gamma$ channels arises from $B\to J/\psi K^{*}(892)$ decays. A major source of this background is due to photons originating from $\pi^0\to \gamma\gamma$ decay that are misidentified as the signal photon. To suppress such contributions, each signal-photon candidate is paired with every other photon in the event with energy greater than $50$ MeV to reconstruct a $\pi^0$ and a veto is applied using $\chi^2_{\pi^0}= ((M_{\gamma\gamma}-M_{\pi^0})/\sigma)^2$, where $M_{\gamma\gamma}$ is the invariant mass of the photon pair, $M_{\pi^0}$ is the nominal $\pi^0$ mass, and $\sigma$ is the resolution of $M_{\gamma\gamma}$ determined from simulation, approximately $5$ MeV. A $B$ candidate is rejected if any photon pair satisfies $\chi^2_{\pi^0}$ smaller than $2.1$ ($3.1$) for $\chi_{c1,2}$ and $2.4$ $(3.1)$ for $\chi_{c1}(3872)$ in Belle (Belle II). Additionally, we suppress background by requiring $\cos\theta_{\text{h}}>-0.7$ for  $\chi_{c1,2}$ and $>-0.78$ for $\chi_{c1}(3872)$, where $\cos\theta_{\text{h}}$ is defined as the cosine of the angle between the momentum of the photon and the direction opposite to the $B$ meson momentum, both evaluated in the rest frame of $X$. This requirement removes over $60\%$ of the background while discarding $20\%$ of signal events. 

\begin{figure*}
\centering
\subfloat{
  \includegraphics[width=0.8\columnwidth]{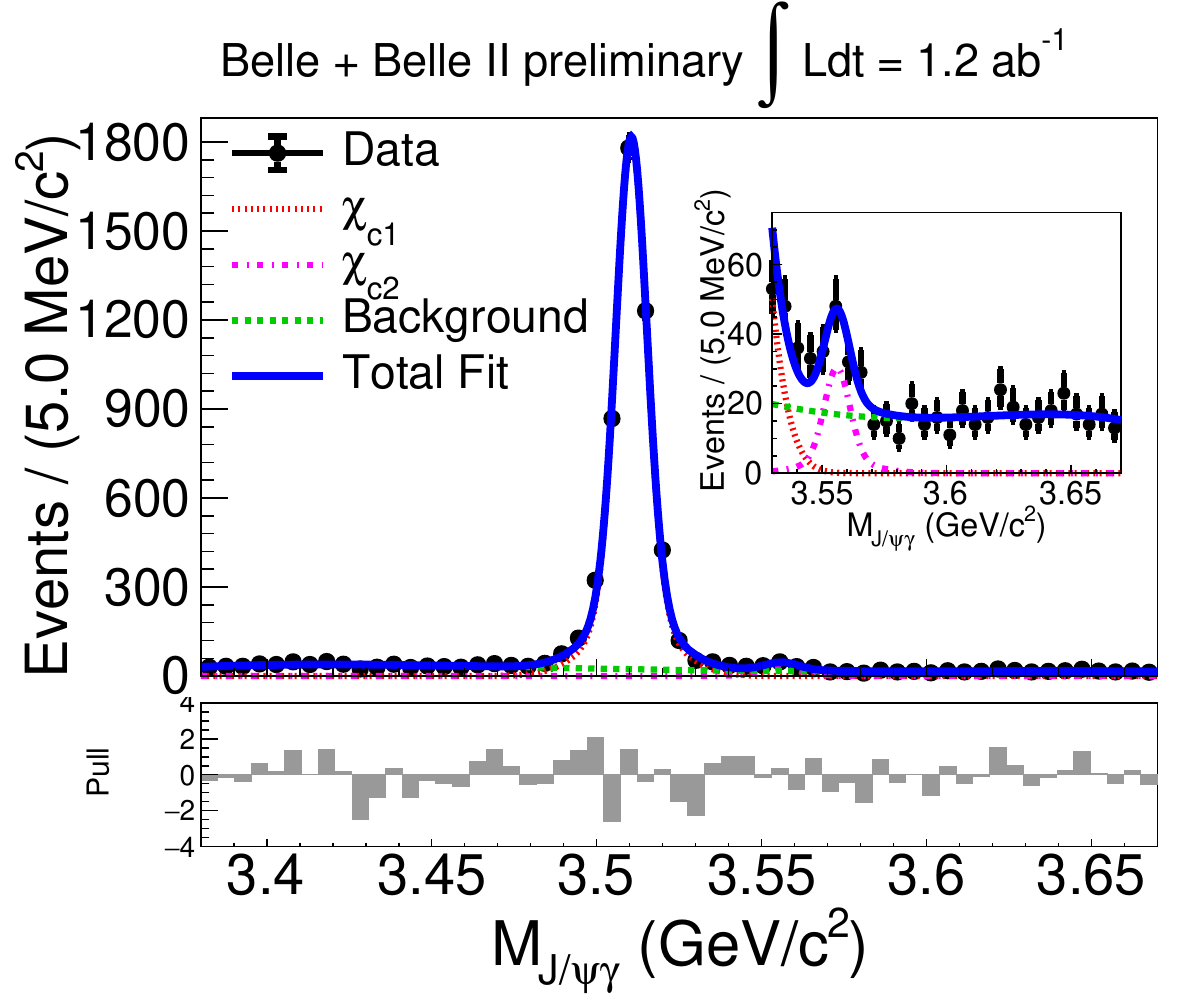}
}
\subfloat{
  \includegraphics[width=0.8\columnwidth]{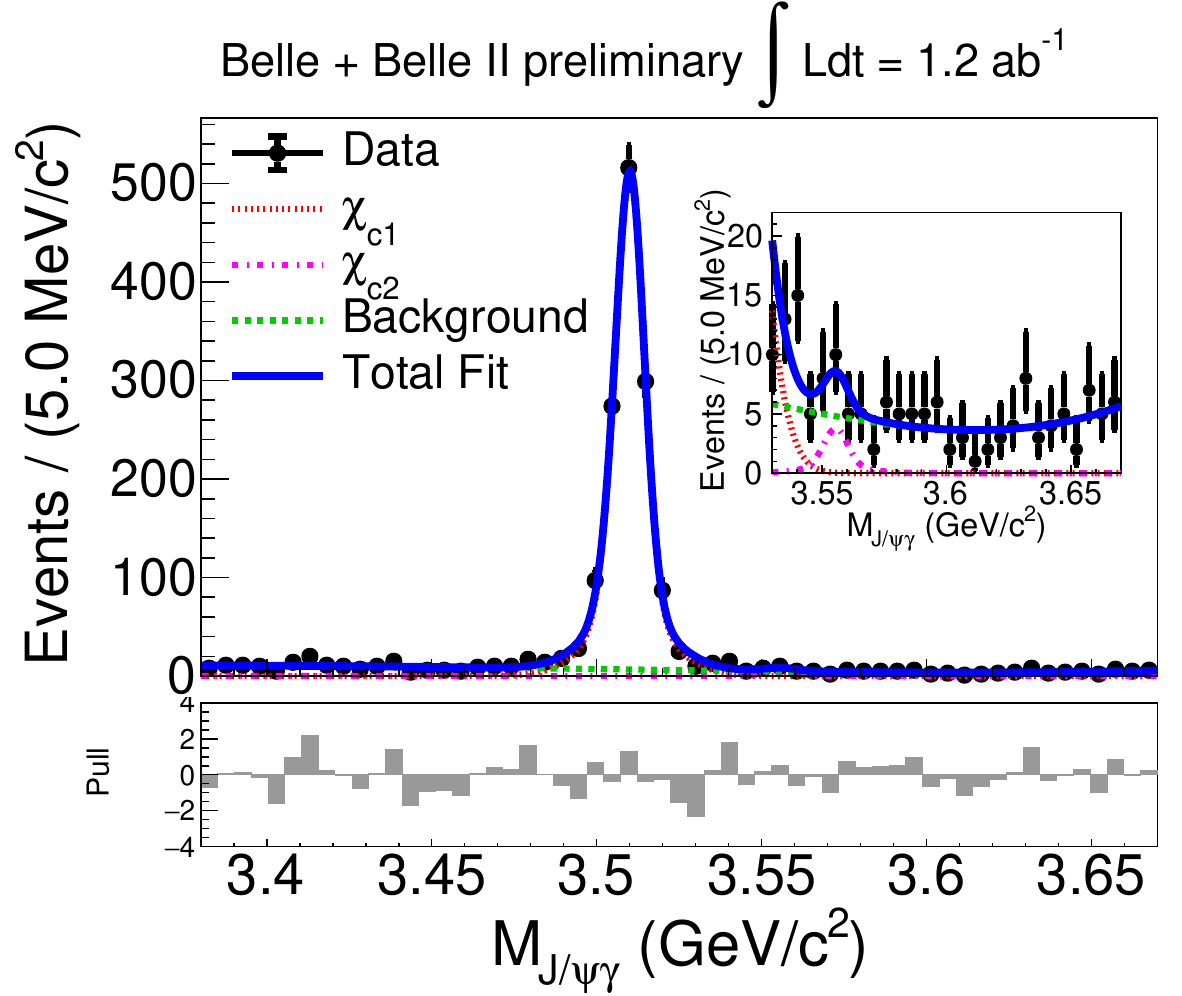}
}
\caption{\justifying Invariant mass distribution of $\chi_{c1,2}\to J/\psi\gamma$ for $B^+\to\chi_{c1,2}K^+$ (left) and  $B^0\to\chi_{c1,2}K^0_S$ (right) channels in combined Belle and Belle II data with fit projections overlaid. The $B\to\chi_{c1}K$ decay is used as a control channel. The points with error bars are data, the solid blue curves show the total fit results, the dotted red and dash-dotted magenta curves correspond to the fitted $\chi_{c1,2}$ signal components, respectively, and the dashed green curves represent the total fitted background components. The inset shows the $\chi_{c2}$ signal region on an enlarged scale.}
\label{fig:Tot_fitsChiCK}
\end{figure*}

For the $\chi_{c1}(3872)\to \psi(2S)\gamma$ channel, the dominant peaking background in the $M_{\psi(2S)\gamma}$ distribution originates from $B\to \psi(2S)K^{*}(892)$ decays, with a smaller peaking contribution from $B\to\psi(2S) K$ decays. Since the photons in this channel have relatively low energy, the $\pi^0$ veto and $\cos\theta_{\rm h}$ requirements are inefficient. Instead, a dedicated $K^*$ veto is applied. We combine a $\pi^0$ or a $\pi^\pm$ with the $\psi(2S) K$ system of $\psi(2S)\gamma K$ candidates to reconstruct $B\to\psi(2S) K^*[\to\pi K]$. The $K^*$ candidates are identified using the beam-constrained mass ($M_{\text{bc}_{K\pi}}$), energy difference ($\Delta E_{K\pi}$), and the invariant mass $M_{K\pi}$. A prominent $K^*(892)$ signal is observed in the $K^+\pi^-$ and $K_S^0\pi^+$ combinations, appearing as a peak in the $M_{K\pi}$ distribution. Candidates satisfying $M_{\text{bc}_{K\pi}}>5.27$ GeV/$c^2$ are vetoed if $-20<\Delta E_{K\pi}<20$ MeV and $0.817<M_{K\pi}<0.967$ GeV/$c^2$. For the $B^+$ channel, depending on the $\psi(2S)$ decay mode, the veto rejects $14\%$--$23\%$ ($30\%$--$37\%$) of the background while reducing the signal events by $2\%$ ($3\%$) in Belle (Belle II). For the $B^0$ channel, the corresponding background rejection is $9\%$--$14\%$ ($25\%$--$30\%$), with a signal loss of $3\%$ ($5\%$).

\begin{figure*}
\centering
\subfloat{
  \includegraphics[width=0.8\columnwidth]{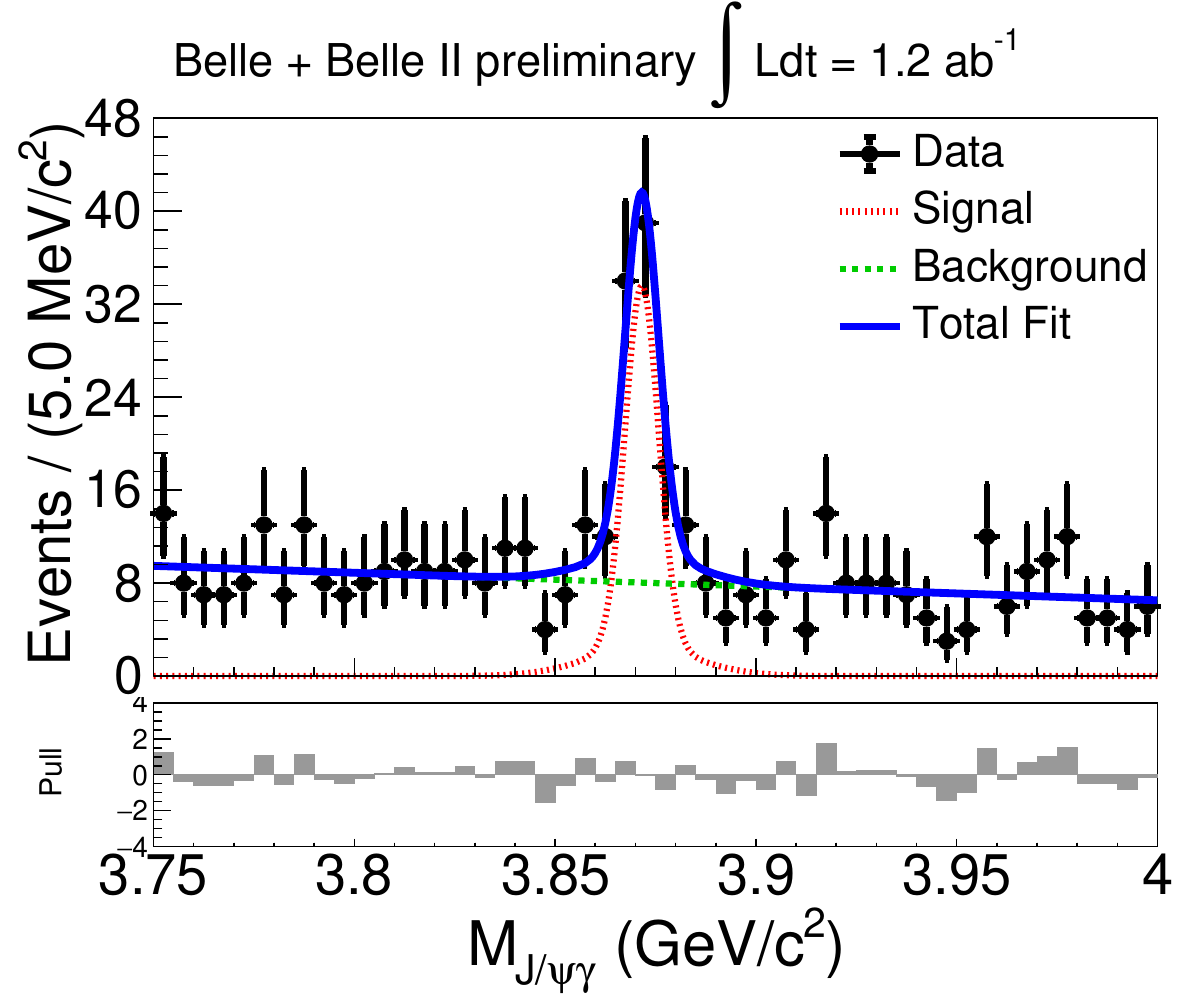}
}
\subfloat{
  \includegraphics[width=0.8\columnwidth]{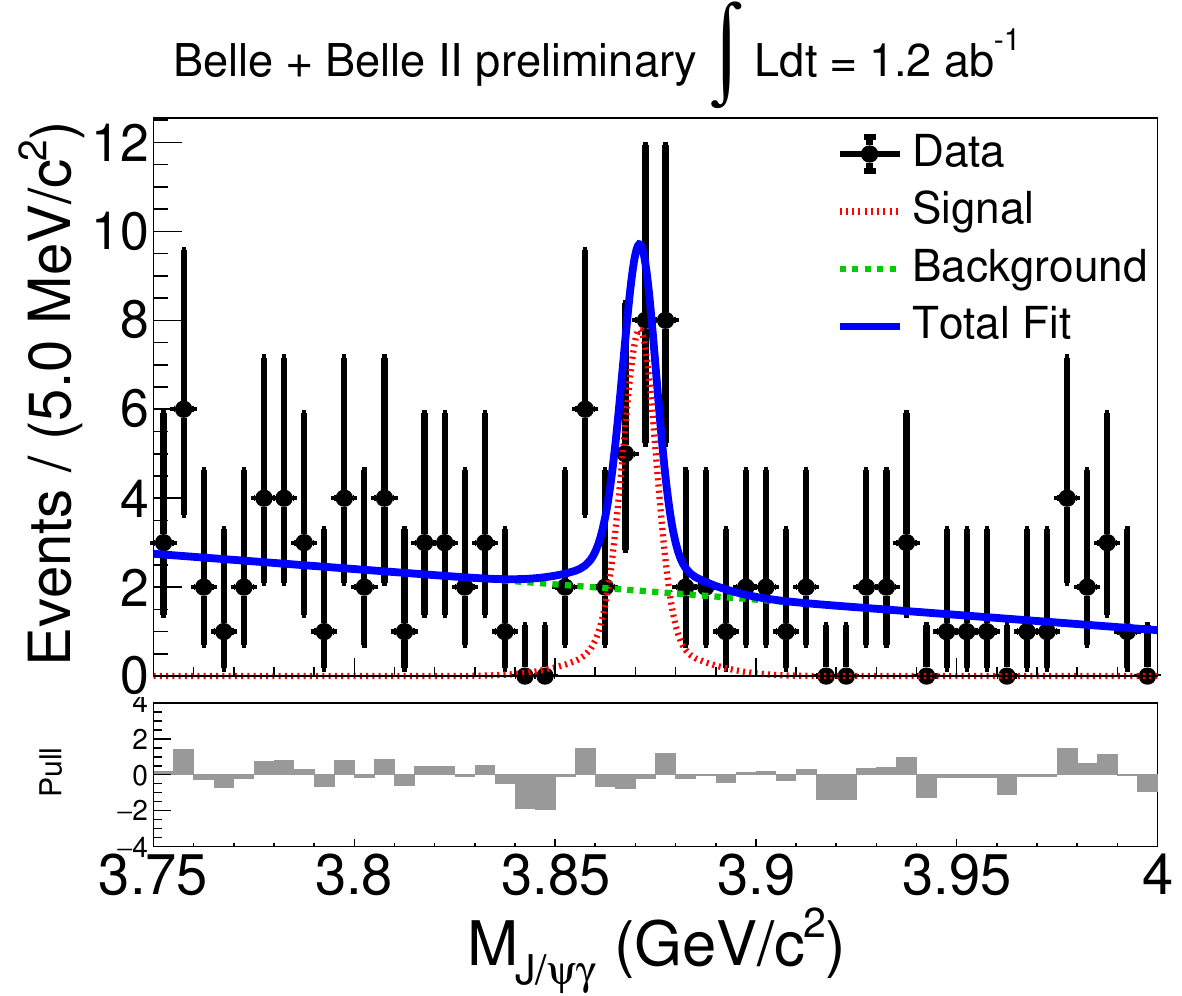}
}
\caption{\justifying Invariant mass distribution of $\chi_{c1}(3872)\to J/\psi\gamma$ for $B^+\to\chi_{c1}(3872)K^+$ (left) and  $B^0\to\chi_{c1}(3872)K^0_S$ (right) channels in combined Belle and Belle II data with fit projections overlaid. The points with error bars are data, the solid blue curves show the total fit results, the dotted red curves correspond to the fitted $\chi_{c1}(3872)$ signal components, and the dashed green curves represent the total fitted background components.}
\label{fig:Tot_fitsXK}
\end{figure*}

After applying all the optimized selection criteria, $0.2\%$--$2\%$  and $22\%$--$33\%$ of the events contain multiple $B$-meson candidates for the $J/\psi\gamma$ and $\psi(2S)\gamma$ channels, respectively. In such cases, we retain the candidate with $M_{\text{bc}}$ closest to the nominal $B$-meson mass of $5.279$ GeV/$c^2$. This criterion selects the correctly reconstructed signal candidate with an efficiency of $84\%$--$97\%$ for the $J/\psi\gamma$ channels and $78\%$--$90\%$ for the $\psi(2S)\gamma$ channels.

\begin{figure*}
\centering
\subfloat{
  \includegraphics[width=0.8\columnwidth]{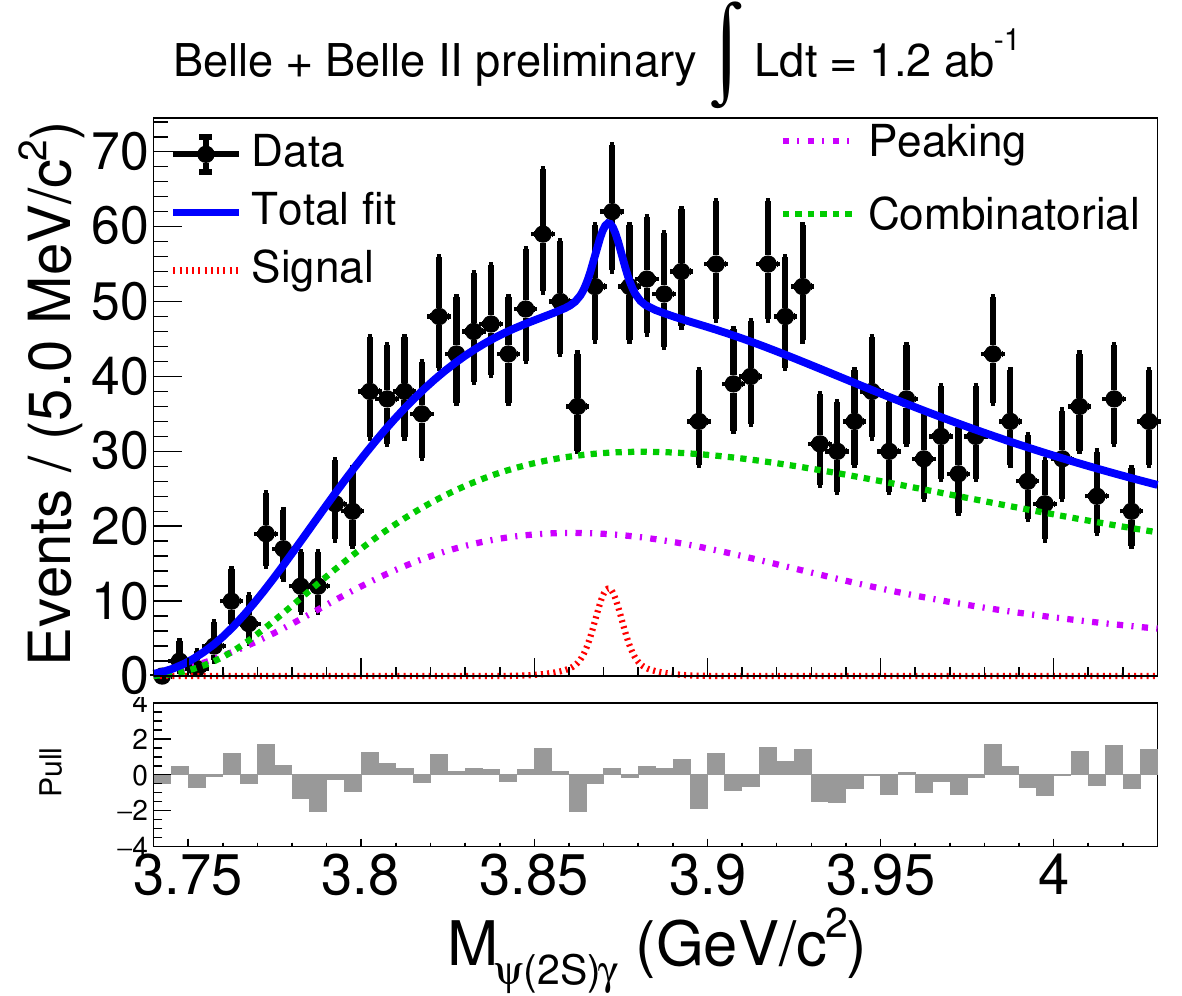}
}
\subfloat{
  \includegraphics[width=0.8\columnwidth]{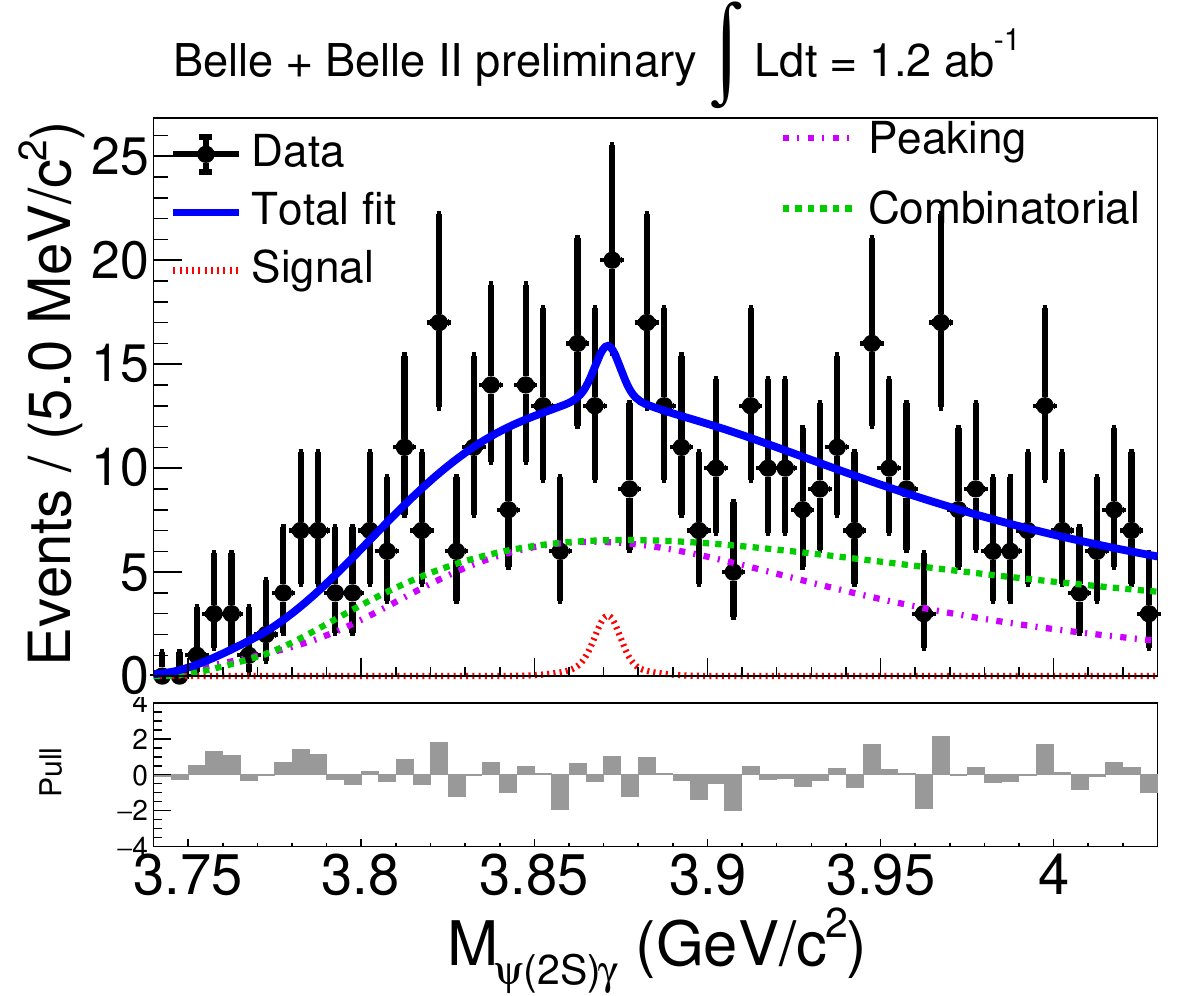}
}
\caption{\justifying Invariant mass distribution of $\chi_{c1}(3872)\to \psi(2S)\gamma$ for $B^+\to\chi_{c1}(3872)K^+$ (left) and  $B^0\to\chi_{c1}(3872)K^0_S$ (right) channels in combined Belle and Belle II data with fit projections overlaid. The points with error bars are data, the solid blue curves show the total fit results, the dotted red curves correspond to the fitted $\chi_{c1}(3872)$ signal components, the dash-dotted violet curves represent the $B\to\psi(2S)K^{*}$ and $B\to\psi(2S)K$ backgrounds and the dashed green curves represent the fitted combinatorial background components.}
\label{fig:Tot_psi2SGamma}
\end{figure*}

\section{SIGNAL EXTRACTION}

Signal yields are extracted from simultaneous one-dimensional unbinned maximum-likelihood fits to the $\psi\gamma$ invariant-mass distributions ($M_{\psi\gamma}$) of the Belle and Belle~II datasets. The relative signal contributions are fixed according to the number of $\Upsilon(4S)$ events and the reconstruction efficiencies of the two datasets, so that both share a common branching fraction. The fit procedure is validated using pseudo-experiments, which confirm that it is unbiased.

The $M_{J/\psi\gamma}$ distributions in the combined Belle and Belle~II data are shown in Fig.~\ref{fig:Tot_fitsChiCK} for the $\chi_{c1,2}\to J/\psi\gamma$ channels. The signal is modeled by the sum of two Gaussian functions with a common mean. For the control channel $B^+\to\chi_{c1}K^+$, the mean and width of the core Gaussian component of the $\chi_{c1}$ signal are treated as free parameters. The $\chi_{c2}$ peak position is fixed relative to the $\chi_{c1}$ mass using the world-average mass difference~\cite{ParticleDataGroup:2026mpi}, while its width is fixed by scaling the core-Gaussian width of the $\chi_{c1}$ signal according to the ratio of the $\chi_{c2}$ and $\chi_{c1}$ widths determined from signal MC fits. A possible $\chi_{c0}\to J/\psi\gamma$ contribution is not included in the nominal fit; its effect is considered as a systematic uncertainty (Sec.~\ref{syst}). In the corresponding $B^0\to\chi_{c1}K^0$ channel, the mean and width of the core Gaussian for the $\chi_{c1}$ signal are fixed to the values obtained from the $B^+$ channel. The remaining signal-shape parameters are fixed to the values obtained from signal MC samples. The combinatorial background is described by a fourth-order polynomial, with all coefficients floated. The signal and background yields are also allowed to float. The results of the simultaneous fits to the Belle and Belle~II datasets are shown in Fig.~\ref{fig:Tot_fitsChiCK}.

The $M_{J/\psi\gamma}$ distributions in the combined Belle and Belle~II data are shown in Fig.~\ref{fig:Tot_fitsXK} for the $\chi_{c1}(3872)\to J/\psi\gamma$ channels. The signal is modeled by the sum of two Gaussian functions with a common mean. The mean and width of the core Gaussian are obtained from signal MC and calibrated using the corresponding values from the $B^+\to\chi_{c1}K^+$ control channel to account for small data--MC differences. The remaining signal-shape parameters are fixed to the values obtained from signal MC samples. The combinatorial background is described by a first-order polynomial. The signal and background yields, together with the polynomial coefficient, are allowed to float in the fit. The simultaneous fit results in Belle and Belle II datasets are shown in Fig.~\ref{fig:Tot_fitsXK}.

The $M_{\psi(2S)\gamma}$ distributions in the combined Belle and Belle II data for the decay $\chi_{c1}(3872)\to\psi(2S)\gamma$ are shown in Fig. \ref{fig:Tot_psi2SGamma}. The signal is modeled by the sum of two Gaussian functions with a common mean. The $B\to\psi(2S)K^{*}$ and $B\to\psi(2S)K$ background components are parametrized by the sum of a Gaussian and a Novosibirsk function \cite{Belle:1999bhb}. The remaining combinatorial background is described by a threshold function,
$
(M_{\psi(2S)\gamma}-M_{\rm Th})^2
\exp\left[a(M_{\psi(2S)\gamma}-M_{\rm Th})+
b(M_{\psi(2S)\gamma}-M_{\rm Th})^2\right],
$
where $M_{\rm Th}$ is the threshold. The peak positions and widths of the signal and peaking-background components, together with $M_{\rm Th}$, are obtained from MC samples and scaled using the mean and width from the $B^+\to\chi_{c1}K^+$ channel to account for differences between data and simulation. The remaining shape parameters are fixed to their MC-determined values. The total signal yield is allowed to float in the fit. The total yield of the $B\to\psi(2S)K^{*}$ and $B\to\psi(2S)K$ background components is also allowed to float in the fit, while the relative fractions of their individual subcomponents are fixed according to the corresponding branching fractions reported in Ref. \cite{ParticleDataGroup:2026mpi}. The yield of the combinatorial background is allowed to float. The simultaneous fit to the Belle and Belle II data for the $\psi(2S)\gamma$ channels is presented in Fig. \ref{fig:Tot_psi2SGamma}.

\begin{table*}
\caption{\justifying Summary of signal yields ($N_{\text{sig}}$), measured branching fractions ($\mathcal{B}$), signal significances ($\mathcal{S}$), including systematic uncertainties and expressed in standard deviations ($\sigma$), and reconstruction efficiencies ($\epsilon$) for the Belle and Belle II datasets. Values in parentheses denote upper limits at $90\%$ credibility level. The uncertainties on $N_{\text{sig}}$ and $\epsilon$ are statistical only, while the first and second uncertainties on $\mathcal{B}$ are statistical and systematic, respectively. For $B\to\chi_{c1,2}K$, $\mathcal{B}$ denotes the branching fraction $\mathcal{B}(B\to\chi_{c1,2}K)$, whereas for $B\to\chi_{c1}(3872)K$, it denotes the product branching fraction $\mathcal{B}(B\to\chi_{c1}(3872)K)\times\mathcal{B}(\chi_{c1}(3872)\to\psi\gamma)$.}
\label{tab1}
\begin{ruledtabular}
\begin{tabular}{cccccc}
& & &  & \multicolumn{2}{c}{$\epsilon(\%)$}\\
 Decay &$N_{\text{sig}}$& & $\mathcal{S}[\sigma]$ &Belle&Belle II \\ \hline
 $\chi_{c1}\to J/\psi\gamma$& &$\mathcal{B}[\times10^{-4}]$& & &\\ 
 $K^+$&   $4853\pm75$ & $5.02\pm0.08\pm0.25$ &$>10$ & $17.34\pm0.06$ &$19.16\pm0.06$\\
 $K^0$ &$1321\pm 38$ & $4.44\pm0.13\pm0.22$ & $>10$ & $16.69\pm0.05$ &$17.26\pm0.05$ \\ \hline
 
 $\chi_{c2}\to J/\psi\gamma$&& $\mathcal{B}[\times10^{-5}]$& && \\ 
 $K^+$  & $90\pm17$ & $1.56\pm0.29\pm0.18$ & $4.9$ & $18.31\pm0.06$ & $20.77\pm0.06$ \\
 $K^0$ &$10.9\pm7.1$ & $0.61\pm0.40\pm0.07(<1.3)$ & $1.1$ & $17.72\pm0.05$ &$18.64\pm0.05$ \\ \hline
 
 $\chi_{c1}(3872)\to J/\psi\gamma$& &$\mathcal{B}[\times10^{-6}]$& & &\\ 
 $K^+$ & $82\pm11$ & $2.52\pm0.34\pm0.13$ &$8.7$ & $19.08\pm0.06$ &$22.99\pm0.06$ \\
 $K^0$ &$19.4\pm5.6$ & $2.08\pm0.60\pm0.12$ & $4.3$ & $16.99\pm0.05$ &$19.37\pm0.05$ \\ \hline
 
 $\chi_{c1}(3872)\to \psi(2S)\gamma$&& $\mathcal{B}[\times10^{-6}]$& & &\\ 
 $K^+$ & $27\pm14$  & $2.45\pm1.27\pm0.45(<4.4)$ & $1.9$ &  $11.77\pm0.05$ & $18.57\pm0.06$ \\
 $K^0$  & $6.7\pm7.7$  & $2.14\pm2.46\pm0.40(<6.1)$ & $0.9$ & $10.69\pm0.05$ & $15.27\pm0.05$ \\
\end{tabular}
\end{ruledtabular}
\end{table*}

The signal yields from the fits and the corresponding significances are presented in Table \ref{tab1}. Signal significances are calculated using the likelihood-ratio test, $\sqrt{-2\ln(\mathcal{L}_0/\mathcal{L}_{\rm max)}}$, where $\mathcal{L}_0$ is the likelihood with the signal yield fixed to zero and $\mathcal{L}_{\rm max}$ is the maximum likelihood. Systematic uncertainties are incorporated by convolving the likelihood function with a Gaussian function whose width corresponds to the fit-related systematic uncertainty discussed later. If no significant signal is observed, a $90\%$ credible upper limit is determined by integrating the likelihood obtained from the fit, including the total systematic uncertainty. We find evidence for $B^+\to\chi_{c2}K^+$, with a signal yield of $90\pm17$ events and a significance of $4.9\sigma$, while no significant signal is observed in the corresponding $B^0$ channel. We observe $\chi_{c1}(3872)\to J/\psi\gamma$ in the $B^+$ channel, with a yield of $82\pm11$ events and a significance of $8.7\sigma$, and find evidence for it in the $B^0$ channel, with a yield of $19.4\pm5.6$ events and a significance of $4.3\sigma$. No significant signal is found for $\chi_{c1}(3872)\to\psi(2S)\gamma$ in either the $B^+$ or $B^0$ channel.

%\begin{figure*}
%\centering
%\subfloat{
 % \includegraphics[width=0.5\columnwidth]{psiJpsipipiK+.pdf}
%}
%\subfloat{
 % \includegraphics[width=0.5\columnwidth]{psillK+.pdf}
%}
%\subfloat{
%  \includegraphics[width=0.5\columnwidth]{psiJpsipipiK+B2.pdf}
%}
%\subfloat{
%  \includegraphics[width=0.5\columnwidth]{psillK+B2.pdf}
%}
%\hfill
%\subfloat{
%  \includegraphics[width=0.5\columnwidth]{psiJpsipipiK0.pdf}
%}
%\subfloat{
%  \includegraphics[width=0.5\columnwidth]{psillK0.pdf}
%}
%\subfloat{
%  \includegraphics[width=0.5\columnwidth]{psiJpsipipiK0B2.pdf}
%}
%\subfloat{
%  \includegraphics[width=0.5\columnwidth]{psillK0B2.pdf}
%}
%\caption{\justifying $1$D UML fit to invariant mass distribution of $\psi(2S)\gamma$ for $B^+\to\chi_{c1}(3872)K^+$ (top) and  $B^0\to\chi_{c1}(3872)K^0_S$ (bottom) channels in Belle and Belle II data. Figure (a,c,e,g) corresponds to $\psi(2S)\to J/\psi\pi^+\pi^-$ and (b,d,f,h) corresponds to $\psi(2S)\to \ell^+\ell^-$. The points with error bars are data, the solid blue curves show the total fit results, the solid red curves correspond to the fitted $\chi_{c1}(3872)$ signal components, the dashed green curves correspond to the fitted $B^+\to\psi(2S)K^{*}(892)^{+}$ background components, the dashed cyan curves correspond to the fitted $B^0\to\psi(2S)K^{*}(892)^{0}$ background components and the dashed black curves represent the remaining fitted background components.}
%\label{fig:psi2SK}
%\end{figure*}

\section{BRANCHING FRACTION MEASUREMENT}

The branching fractions are calculated using 
\begin{equation}
\mathcal{B}=\frac{N_{\text{sig}}}{2f_x\left[\sum_i\left(N^{\text{B1}}_{\Upsilon(4S)}\epsilon^{\text{B1}}_i\mathcal{B}_i+N^{\text{B2}}_{\Upsilon(4S)}\epsilon^{\text{B2}}_i\mathcal{B}_i\right )\right]}
\end{equation}
where $N_{\text{sig}}$ represents the signal yield from the fit, $N^{\text{B1, B2}}_{\Upsilon(4S)}$ denotes the total number of $\Upsilon(4S)$ events in the Belle or Belle~II dataset, and $f_x$ is the production fraction of charged $\left(f_{+-}=0.5113^{+0.0073}_{-0.0108}\right)$ or neutral ($f_{00}=0.4861^{+0.0074}_{-0.0080}$) $B\bar{B}$ pairs~\cite{HFLAV:2024ctg}. The index $i$ runs over the reconstructed $\psi$ decay modes, $\varepsilon_i^{\text{B1,B2}}$ is the reconstruction efficiency (including all selection criteria) for Belle or Belle~II, and $\mathcal{B}_i$ is the corresponding secondary branching fraction, taken from Ref. \cite{ParticleDataGroup:2026mpi}. For $\chi_{c1,2}$, $\mathcal{B}_i=\mathcal{B}(\chi_{c1,2}\to J/\psi\gamma)\,\mathcal{B}(J/\psi\to\ell^+\ell^-)$. For $\chi_{c1}(3872)\to J/\psi\gamma$, $\mathcal{B}_i=\mathcal{B}(J/\psi\to\ell^+\ell^-)$, while for $\chi_{c1}(3872)\to\psi(2S)\gamma$, $\mathcal{B}_i$ is either $\mathcal{B}(\psi(2S)\to\ell^+\ell^-)$ or $\mathcal{B}(\psi(2S)\to J/\psi\pi^+\pi^-)\,\mathcal{B}(J/\psi\to\ell^+\ell^-)$, depending on the $\psi(2S)$ decay mode. For the $B^0$ modes, $\mathcal{B}_i$ additionally includes $\mathcal{B}(K^0\to K^0_S)\,\mathcal{B}(K^0_S\to\pi^+\pi^-)$. The reconstruction efficiencies are obtained from signal MC simulation and corrected for data--MC differences determined from control samples. The measured branching fractions of the control channels, $B^+\to\chi_{c1}K^+$ and $B^0\to\chi_{c1}K^0$, are consistent with the corresponding world-average values~\cite{ParticleDataGroup:2026mpi}. The calculated branching fractions, the corresponding significances, and the efficiencies are summarized in Table~\ref{tab1}. 

\section{Branching Fraction SYSTEMATIC UNCERTAINTIES}\label{syst}

We consider several sources of systematic uncertainties, arising from $N^{\text{B1, B2}}_{\Upsilon(4S)}$, $f_x$, detection efficiency (tracking, PID, $\gamma$ detection, $K^0_S$ reconstruction), size of the Monte Carlo sample, secondary branching fractions, fit procedure, data–MC differences in selection efficiency and the best-candidate selection as described below. For each systematic source except $f_x$ and secondary branching fractions, the uncertainties are treated as fully uncorrelated for the Belle and Belle II data samples. The total systematic uncertainty is obtained by summing the individual contributions in quadrature. All the systematic uncertainties for branching fraction measurements are summarized in Table \ref{tab2}. 

The relative uncertainties of $N^{\text{B1, B2}}_{\Upsilon(4S)}$ are $1.4\%$ for Belle \cite{PhysRevLett.130.261802} and $1.5\%$ for Belle II \cite{PhysRevD.110.L031106}, and are combined into a total uncertainty weighted by $\sum_i\left(N^{\text{B1, B2}}_{\Upsilon(4S)}\epsilon^{\text{B1,B2}}_i\mathcal{B}_i\right)$. The uncertainties associated with the fractions $f_{+-}$ and $f_{00}$ are $2.1\%$ and $1.7\%$ \cite{HFLAV:2024ctg}, respectively. The uncertainty in the charged particle tracking efficiency is estimated to be $0.35\%$ ($0.38\%$) per track for Belle (Belle II), as determined from the data control samples described in Ref. \cite{Belle:2024xcs}. The PID efficiency uncertainties per track are determined as $1.5\%$ ($1.2\%$) for electron, $2.4\%$ ($1.6\%$) for muon, $0.5\%-0.8\%$ ($0.6\%-0.7\%$) for kaon and $0.8\%$ ($0.1\%$) for pion in Belle (Belle II). These uncertainties are evaluated using the control samples $J/\psi\to\ell^+\ell^-$ for leptons and $D^{*+}\to D^0(\to K^-\pi^+)\pi^+$ for kaon (pion). The $K^0_S$ reconstruction uncertainty is evaluated to be $0.8\%$ ($2.5\%$) at Belle (Belle II). The photon detection uncertainty is estimated to be $2\%$ ($0.4\%$--$2.7\%$) for Belle (Belle II), using radiative Bhabha and muon-pair events, respectively. The MC sample size uncertainty accounts for the statistical uncertainty associated with the finite size of the signal MC sample and is evaluated using a binomial uncertainty. The uncertainties of secondary branching fractions are taken from Ref. \cite{ParticleDataGroup:2026mpi}.

\begin{table}
\caption{Summary of fractional systematic uncertainties (\%) for branching fraction measurements.}
\label{tab2}
\begin{ruledtabular}
\begin{tabular}{ccccccccc}
&\multicolumn{2}{c}{$\chi_{c1}$} & \multicolumn{2}{c}{$\chi_{c2}$} &\multicolumn{2}{c}{\makecell{$\chi_{c1}(3872)$\\$[\to J/\psi\gamma]$}}  &\multicolumn{2}{c}{\makecell{$\chi_{c1}(3872)$\\$[\to \psi(2S)\gamma]$}} \\
 Source& $B^+$& $B^0$ & $B^+$& $B^0$& $B^+$& $B^0$ & $B^+$& $B^0$ \\ \hline
 $N_{\Upsilon(4S)}$& $1.0$ & $1.0$ & $1.0$& $1.0$& $1.0$& $1.0$ & $1.0$& $1.0$ \\ 
 $f_x$& $2.1$& $1.7$ & $2.1$& $1.7$& $2.1$& $1.7$ & $2.1$& $1.7$ \\ 
 Tracking& $0.8$& $1.0$ & $0.8$& $1.0$& $0.8$& $1.0$ & $1.0$& $1.2$ \\
 Lepton ID& $1.7$& $1.7$ & $1.6$& $1.6$& $1.5$& $1.5$ & $1.6$& $1.6$ \\ 
 Hadron ID& $0.4$& $-$ & $0.4$& $-$& $0.6$& $-$ & $0.6$& $0.4$ \\ 
 $K^0_S$& $-$& $1.1$ & $-$& $1.1$& $-$& $1.2$ & $-$& $1.2$ \\ 
 Photon& $1.3$& $1.3$ & $1.3$& $1.3$& $1.2$& $1.2$ & $1.6$& $1.6$ \\ 
 $\mathcal{B}_{\text{second}}$& $3.5$& $3.6$ & $4.0$& $4.2$& $0.4$& $0.4$ & $1.7$& $1.7$ \\ 
 MC sample size& $0.2$& $0.3$ & $0.2$& $0.3$& $0.2$& $0.3$ & $0.2$& $0.3$ \\ 
 Fitting& $0.5$& $0.7$ & $10.0$& $10.0$& $4.0$& $4.7$ & $14.2$& $14.6$ \\ 
Data-MC difference& $0.8$& $0.8$ & $0.8$& $0.8$& $0.8$& $0.8$ & $1.0$& $1.0$ \\
Best-Cand. Selection& $0.0$& $0.0$ & $2.0$& $2.0$& $0.0$& $0.0$ & $11.1$& $11.1$ \\\hline
 Total & $4.9$& $5.0$ & $11.4$& $11.5$& $5.2$& $5.7$ & $18.4$& $18.8$
\end{tabular}
\end{ruledtabular}
\end{table}

The systematic uncertainties associated with the fitting procedure are evaluated by varying the signal and background parametrization. For the signal PDF, the fixed shape parameters are conservatively varied individually upward and downward by their fitted uncertainties, as determined from simulated samples. To determine the systematic uncertainty associated with the background parametrization for the $J/\psi\gamma$ channels, the order of the polynomial used to describe the background is varied. For the $\chi_{c1,2}\to J/\psi\gamma$ channels, the polynomial order is varied to third and fifth order, while for the $\chi_{c1}(3872)\to J/\psi\gamma$ channel, it is varied to second order. Additionally, the potential contribution from $\chi_{c0}\to J/\psi\gamma$, which is not explicitly included in the nominal fit, is considered for the $\chi_{c1,2}\to J/\psi\gamma$ channels by including an additional $\chi_{c0}$ component in the fit PDF. For the $\psi(2S)\gamma$ channels, the functional forms of the background PDFs are kept unchanged, while the fixed shape parameters of the chosen PDFs are varied individually upward and downward by their fitted uncertainties, obtained from simulated samples. In addition, the fixed fractions of the $B\to\psi(2S)K^*$ and $B\to\psi(2S)K$ background components are varied according to the $\pm1\sigma$ uncertainties of their respective branching fractions. For each variation, the full simultaneous fit to the Belle and Belle II data samples is repeated, and the largest change in the fitted signal yield is assigned as the corresponding systematic uncertainty. The dominant contributions arise from the choice of background PDF for the $J/\psi\gamma$ channels and from the threshold-function parametrization of the combinatorial background in the $\psi(2S)\gamma$ channels. The resulting contributions are included in the Fitting category in Table~\ref{tab2}.

Potential differences in the selection efficiency between data and simulated samples, denoted as Data--MC difference in Table~\ref{tab2}, are evaluated using the control channel $B^+\to\chi_{c1}K^+$. For the $\chi_{c1,2}$ and $\chi_{c1}(3872)\to J/\psi\gamma$ channels, the selection efficiency of the $M_{\text{bc}}$, $\Delta E$, $\chi^{2}_{\pi^0}$, $\cos\theta_{\text{h}}$ and $R_2$ requirements is determined from the signal yields before and after applying them, separately for data and simulation, and the difference between the two, $0.9\%$ ($1.5\%$) for Belle (Belle~II), is taken as the systematic uncertainty. For the $\chi_{c1}(3872)\to\psi(2S)\gamma$ channels, where the $\chi^{2}_{\pi^0}$ and $\cos\theta_{\text{h}}$ requirements are not applied, the selection efficiency of the $M_{\rm bc}$, $\Delta E$ and $R_2$ requirements is determined in the same way, while the selection efficiency of the $K^*$ veto, which is applied only in these channels, is evaluated using $B\to J/\psi K^*$ candidates reconstructed in the $B^+\to\chi_{c1}K^+$ sample. The resulting  total uncertainty for these channels is $1.0\%$ ($1.8\%$) for Belle (Belle~II). The systematic uncertainty associated with the best-candidate selection is evaluated by comparing the measured branching fractions obtained using the nominal candidate selection criterion and an alternative criterion that selects the candidate with the smallest absolute value of $\Delta E$.

\section{$R_K$ AND $R_{\psi\gamma}$ measurement and systematic uncertainties}
The ratio $R_K$ is determined from a simultaneous fit to the $B^+$ and $B^0$ channels of $\chi_{c1}(3872)\to J/\psi\gamma$ in the Belle and Belle II datasets, in which the total signal yield and $R_K$ are free parameters. To determine $R_{\psi\gamma}$, we perform a simultaneous fit to the $B^+$ and $B^0$ channels of $\chi_{c1}(3872)\to\psi(2S)\gamma$ in the two datasets, with the $\chi_{c1}(3872)\to J/\psi\gamma$ signal yield and $R_K$ fixed to the values obtained from the previous fit. In both fits, the relative contributions of the $B^+$ and $B^0$ channels are fixed using $N_{\Upsilon(4S)}$, $f_x$, reconstruction efficiencies, and secondary branching fractions. Since no significant signal is observed for $\chi_{c1}(3872)\to\psi(2S)\gamma$, we set a $90\%$ credible upper limit on $R_{\psi\gamma}$ by integrating its likelihood function from the simultaneous fit of $\chi_{c1}(3872)\to\psi(2S)\gamma$, with the total systematic uncertainty included.

\begin{table}
\caption{Summary of fractional systematic uncertainties (\%) for measurement of $R_K$ and $R_{\psi\gamma}$.}
\label{tab3}
\begin{ruledtabular}
\begin{tabular}{ccccccccc}
 Source& $R_K$& $R_{\psi\gamma}$  \\ \hline
 $f_x$& $2.9$& $0.2$ \\ 
 Tracking& $0.3$& $0.0$ \\
 Lepton ID& $-$& $0.1$  \\ 
 Hadron ID& $0.6$& $0.4$  \\ 
 $K^0_S$& $1.1$& $0.0$ \\ 
 Photon& $-$& $0.2$ \\ 
 $\mathcal{B}_{\text{second}}$& $-$& $1.7$ \\ 
 MC sample size& $0.4$& $0.2$ \\ 
 Fitting& $6.2$& $12.3$  \\ 
Data-MC difference& $-$& $1.0$  \\
Best-Cand. Selection& $0.0$& $9.2$  \\\hline
 Total & $7.0$& $15.5$ 
\end{tabular}
\end{ruledtabular}
\end{table}

The uncertainties associated with $N_{\Upsilon(4S)}$, lepton identification, photon detection, common secondary branching fractions and data–MC differences in the selection efficiency fully cancel in the measurement of \(R_K\). The uncertainty on the ratio $f^{+-}/f^{00}=1.052\pm0.031$~\cite{HFLAV:2024ctg} is $2.9\%$. The tracking uncertainties partially cancel. The uncertainties due to the limited MC sample size and the fit procedure are obtained by combining the corresponding $B^+$ and $B^0$ uncertainties in quadrature.

In the measurement of \(R_{\psi\gamma}\), the uncertainty associated with  $N_{\Upsilon(4S)}$ fully cancels. The tracking and \(K_S^0\) reconstruction uncertainties are negligible due to the assumed full correlation between the \(J/\psi\gamma\) and \(\psi(2S)\gamma\) channels. Similarly, the photon detection efficiency uncertainty is substantially reduced. The uncertainty associated with \(f_x\), which affects the relative contributions of the \(B^+\) and \(B^0\) channels to \(R_{\psi\gamma}\), is evaluated using standard error propagation, with a \(100\%\) anticorrelation assumed between the two production fractions. The uncertainty arising from $R_K$ is evaluated in a similar manner and is found to be negligible. The PID uncertainties partially cancel. The uncertainties in the \(B^+\) and \(B^0\) channels are combined by weighting their contributions according to $\sum_i\left(f_xN^{\text{B1, B2}}_{\Upsilon(4S)}\epsilon^{\text{B1,B2}}_i\mathcal{B}_i\right)$. The systematic uncertainties for the measurement of $R_K$ and $R_{\psi\gamma}$ are summarized in Table \ref{tab3}.

We measure \(R_K=0.83\pm0.26\,(\mathrm{stat})\pm0.06\,(\mathrm{syst})\). We also measure \(R_{\psi\gamma}=0.95\pm0.45\,(\mathrm{stat})\pm0.15\,(\mathrm{syst})\), and set a \(90\%\) credible upper limit of \(R_{\psi\gamma}<1.7\).

\section{SUMMARY AND DISCUSSION}
In summary, using $711$ fb$^{-1}$ of data collected by the Belle experiment and $491$ fb$^{-1}$ of data collected by the Belle II experiment, we observe the decay  $\chi_{c1}(3872)\to J/\psi\gamma$ in $B^+\to\chi_{c1}(3872)K^+$ decays with a significance of $8.7\sigma$, and find evidence for it in $B^0\to\chi_{c1}(3872)K^0$ decays with a significance of $4.3\sigma$. The corresponding product branching fractions are measured to be $\mathcal{B}(B^+\to \chi_{c1}(3872)K^+)\times\mathcal{B}(\chi_{c1}(3872)\to J/\psi\gamma)=(2.52\pm0.34\pm0.13)\times10^{-6}$ and $\mathcal{B}(B^0\to \chi_{c1}(3872)K^0)\times\mathcal{B}(\chi_{c1}(3872)\to J/\psi\gamma)=(2.08\pm0.60\pm0.12)\times10^{-6}$. In both cases, the first uncertainties are statistical and the second are systematic. These measurements are consistent with previous measurements \cite{PhysRevLett.102.132001, PhysRevLett.107.091803}. The measured branching-fraction ratio $R_K=\mathcal{B}(B^0\to\chi_{c1}(3872)K^0)/\mathcal{B}(B^+\to\chi_{c1}(3872)K^+)$ is $0.83\pm0.26(\mathrm{stat})\pm0.06(\mathrm{syst})$. No significant signal is observed for the decay $\chi_{c1}(3872)\to\psi(2S)\gamma$. The ratio of branching fractions, $R_{\psi\gamma}=\mathcal{B}(\chi_{c1}(3872)\to\psi(2S)\gamma)/\mathcal{B}(\chi_{c1}(3872)\to J/\psi\gamma)$, is measured to be $0.95\pm0.45(\mathrm{stat})\pm0.15(\mathrm{syst})$, and a $90\%$ credible upper limit of $R_{\psi\gamma}<1.7$ is set. The upper limit on $R_{\psi\gamma}$ improves upon the previous Belle upper limit and is consistent with the recent LHCb measurement \cite{LHCb:2024tpv}, while providing a tighter upper bound than the BaBar measurement \cite{PhysRevLett.102.132001}. The upper limit from BESIII \cite{PhysRevLett.124.242001} remains more stringent. The measured value of $R_K$, together with the upper limit on $R_{\psi\gamma}$, disfavors interpretations predicting a significant difference in $\chi_{c1}(3872)$ production between $B^0$ and $B^+$ decays or a large radiative transition rate for $\chi_{c1}(3872)\to\psi(2S)\gamma$. These results are compatible with models in which the $\chi_{c1}(3872)$ is an admixture of compact charmonium and $D^0\bar{D}^{*0}$ molecule. We also find evidence for the decay $B^+\to\chi_{c2}K^+$ with a signal significance of $4.9\sigma$. We measure the branching fraction to be $\mathcal{B}(B^+\to\chi_{c2} K^+)=(1.56\pm0.29(\mathrm{stat})\pm0.18(\mathrm{syst}))\times10^{-5}$, consistent with the world-average result \cite{ParticleDataGroup:2026mpi}. The results presented in this work supersede the previous Belle measurement \cite{PhysRevLett.107.091803}.

%We also report the first evidence of $B^+\to\chi_{c1}(3872)[\to \psi(2S)\gamma]K^+$ using Belle and Belle II data.   
% which is consistent with previous measurement reported by LHCb \cite{LHCb:2024tpv}

\section*{Acknowledgements}
%\begin{acknowledgments}
% Policy from October 20, 2022
This work, based on data collected using the Belle II detector, which was built and commissioned prior to March 2019,
%Belle1 and data collected using the Belle detector, which was operated until June 2010,
was supported by
%Armenia
Higher Education and Science Committee of the Republic of Armenia Grant No.~23LCG-1C011;
%Australia
Australian Research Council and Research Grants
No.~DP200101792, % Jackson
No.~DP210101900, % Urquijo
No.~DP210102831, % Sevior
No.~DE220100462, % Hsu
No.~LE210100098, % Infrastructure
and
No.~LE230100085; % Infrastructure
%Austria
Austrian Federal Ministry of Education, Science and Research,
Austrian Science Fund (FWF) Grants
DOI:~10.55776/P34529,
DOI:~10.55776/J4731,
DOI:~10.55776/J4625,
DOI:~10.55776/M3153,
and
DOI:~10.55776/PAT1836324,
and
Horizon 2020 ERC Starting Grant No.~947006 ``InterLeptons'';
%Canada
Natural Sciences and Engineering Research Council of Canada, Digital Research Alliance of Canada, and Canada Foundation for Innovation;
%China
National Key R\&D Program of China under Contract No.~2024YFA1610503,
and
No.~2024YFA1610504
National Natural Science Foundation of China and Research Grants
No.~11575017,
No.~11761141009,
No.~11705209,
No.~11975076,
No.~12135005,
No.~12150004,
No.~12161141008,
No.~12405099,
No.~12475093,
and
No.~12175041,
and Shandong Provincial Natural Science Foundation Project~ZR2022JQ02;
%Czech Republic
the Czech Science Foundation Grant No. 22-18469S,  Regional funds of EU/MEYS: OPJAK
FORTE CZ.02.01.01/00/22\_008/0004632 
and
Charles University Grant Agency project No. 246122;
%EU
European Research Council, Seventh Framework PIEF-GA-2013-622527,
Horizon 2020 ERC-Advanced Grants No.~267104 and No.~884719,
Horizon 2020 ERC-Consolidator Grant No.~819127,
Horizon 2020 Marie Sklodowska-Curie Grant Agreement No.~700525 ``NIOBE''
and
No.~101026516,
and
Horizon Europe Marie Sklodowska-Curie Staff Exchange project JENNIFER3 Grant Agreement No.~101183137 (European grants);
%France
L’Institut National de Physique Nucl\'eaire et de Physique des
Particules (IN2P3) du CNRS under Project Identification No.
CNRS-IN2P3-14-PP-033
and L’Agence Nationale de la Recherche (ANR) under Grant No. ANR-23-CE31-
0018 and ANR-25-CE31-1333 (France);
%Germany
BMFTR, DFG, HGF, MPG, and AvH Foundation (Germany);
%India
Department of Atomic Energy under Project Identification No.~RTI 4002,
Department of Science and Technology,
and
UPES SEED funding programs
No.~UPES/R\&D-SEED-INFRA/17052023/01 and
No.~UPES/R\&D-SOE/20062022/06 (India);
%Israel
Israel Science Foundation Grant No.~2476/17,
U.S.-Israel Binational Science Foundation Grant No.~2016113, and
Israel Ministry of Science Grant No.~3-16543;
%Italy
Istituto Nazionale di Fisica Nucleare and the Research Grants BELLE2,
and
the ICSC – Centro Nazionale di Ricerca in High Performance Computing, Big Data and Quantum Computing, funded by European Union – NextGenerationEU;
%Japan
Japan Society for the Promotion of Science, Grant-in-Aid for Scientific Research Grants
No.~16H03993,
No.~16H06492,
No.~16K05323,
No.~17H01133,
No.~17H05405,
No.~18K03621,
No.~18H03710,
No.~18H05226,
No.~19H00682, % Niigata
No.~20H05850,
No.~20H05858,
No.~22H00144,
No.~22K14056,
No.~22K21347,
No.~23H05433,
No.~26220706,
No.~26400255,
and
No.~26H02056,
%the National Institute of Informatics, and Science Information NETwork 5 (SINET5), 
and
the Ministry of Education, Culture, Sports, Science, and Technology (MEXT) of Japan;  
%Korea
National Research Foundation (NRF) of Korea Grants
No.~2021R1-F1A-1064008,
No.~2022R1-A2C-1003993,
No.~RS-2018-NR031074,
No.~RS-2021-NR060129,
No.~RS-2024-00354342,
No.~RS-2025-02219521,
No.~RS-2026-25471491,
No.~RS-2026-25480677,
and
No.~RS-2026-25486791,
Radiation Science Research Institute,
Foreign Large-Size Research Facility Application Supporting project,
the Global Science Experimental Data Hub Center, the Korea Institute of Science and
Technology Information (K26L1M2C3)
and
KREONET/GLORIAD;
%Malaysia
Universiti Malaya RU grant, Akademi Sains Malaysia, and Ministry of Education Malaysia;
%Mexico
% CINVESTAV-IPN, UNAM, UAS, BUAP and CONACYT are funded under
Frontiers of Science Program Contracts
No.~FOINS-296,
No.~CB-221329,
No.~CB-236394,
No.~CB-254409,
and
No.~CB-180023, and SEP-CINVESTAV Research Grant No.~237 (Mexico);
%Poland
the Polish Ministry of Science and Higher Education and the National Science Center;
%Russia
the Ministry of Science and Higher Education of the Russian Federation
and
the HSE University Basic Research Program, Moscow;
%Saudi Arabia
University of Tabuk Research Grants
No.~S-0256-1438 and No.~S-0280-1439 (Saudi Arabia);
%Slovenia
Slovenian Research Agency and Research Grants
No.~J1-50010
and
No.~P1-0135;
%Spain
Ikerbasque, Basque Foundation for Science,
State Agency for Research of the Spanish Ministry of Science and Innovation through Grant No. PID2022-136510NB-C33, Spain,
the Severo Ochoa project CEX2023-001292-S funded by MICIU/AEI, State Secretariat for
Telecommunications and Digital Infrastructure with reference
TSI-069100-2023-0012, State Agency for Research of the Spanish Ministry
of Science, Innovation and Universities through Grant No
PID2024-156645NB-C21;
%Swiss (Belle 1)
%Belle1 the Swiss National Science Foundation;
%Sweden
The Knut and Alice Wallenberg Foundation (Sweden), Contracts No.~2021.0174, No.~2021.0299, and No.~2023.0315;
%Taiwan
National Science and Technology Council,
and
Ministry of Education (Taiwan);
%Thailand
Thailand Center of Excellence in Physics;
%Turkey
TUBITAK ULAKBIM (Turkey);
%Ukraine
National Research Foundation of Ukraine, Project No.~2020.02/0257,
and
Ministry of Education and Science of Ukraine;
%USA
the U.S. National Science Foundation and Research Grants
No.~PHY-1913789 % Indiana CEEM
and
No.~PHY-2111604, % Luther
and the U.S. Department of Energy and Research Awards
No.~DE-AC06-76RLO1830, % PNNL
No.~DE-SC0007983, % Wayne State
No.~DE-SC0009824, % Florida
No.~DE-SC0009973, % VPI
No.~DE-SC0010007, % Duke
No.~DE-SC0010073, % South Carolina
No.~DE-SC0010118, % Carnegie Mellon
No.~DE-SC0010504, % Hawaii
No.~DE-SC0011784, % Cincinnati
No.~DE-SC0012704, % BNL
No.~DE-SC0019230, % Duke
No.~DE-SC0021616, % Mississippi
No.~DE-SC0022350, % Louisville
No.~DE-SC0023470; % South Alabama
%last group
and
%Vietnam
the Vietnam Academy of Science and Technology (VAST) under Grant
No.~DL0000.05/26-27.

% Policy from October 20, 2022
These acknowledgements are not to be interpreted as an endorsement of any statement made
by any of our institutes, funding agencies, governments, or their representatives.

We thank the SuperKEKB team for delivering high-luminosity collisions;
the KEK cryogenics group for the efficient operation of the detector solenoid magnet and IBBelle on site;
the KEK Computing Research Center for on-site computing support; the NII for SINET6 network support;
and the raw-data centers hosted by BNL, DESY, GridKa, IN2P3, INFN, 
%Belle1 PNNL/EMSL, 
and the University of Victoria.
%\end{acknowledgments}
%\include{acknowledgements}

\nocite{*}
\bibliographystyle{apsrev4-2}
\bibliography{paper}% Produces the bibliography via BibTeX.

\end{document}